# Junction-free semiconductor photodetector

*Liyun Liu[1,2,#], Xiaoyi Liu[1,2,#,*], Ruoqian Gao[3,#,*], Kai Wu[1,2], Xinchen Li[1,2], Ziming Wang[1,2], Xingsi Liu[4], Xinyun Zhu[4], Yuqi Zhang[1,2], Yanchao Wang[5], Yuwei Shan[6], Cheng Zhang[1,2], Shaojun Wang[1,2], Jiong Yang[1,2], Wenfei Dong[3], Tarik Bourouina[7], Cheng-Wei Qiu[4,8,*], Wei Li[6,*], Xiaofeng Li[1,2,*]*

[1]School of Optoelectronic Science and Engineering & Collaborative Innovation Center of Suzhou Nano Science and Technology, Soochow University, Suzhou, China;

[2]Key Lab of Advanced Optical Manufacturing Technologies of Jiangsu Province & Key Lab of Modern Optical Technologies of Education Ministry of China, Soochow University, Suzhou, China;

[3]Suzhou Institute of Biomedical Engineering and Technology of the Chinese Academy of Sciences, Suzhou, China;

[4]Department of Electrical and Computer Engineering, National University of Singapore, Singapore, Singapore;

[5]State Key Laboratory of Advanced Manufacturing for Optical Systems, Changchun Institute of Optics, Fine Mechanics and Physics, Chinese Academy of Sciences, Changchun, China;

[6]GPL Photonics Laboratory, State Key Laboratory of Luminescence Science and Technology, Changchun Institute of Optics, Fine Mechanics and Physics, Chinese Academy of Sciences, Changchun, China;

[7]ESYCOM Lab, UMR 9007 CNRS, Univ Gustave Eiffel, Marne-la-Vallée, France;

[8]Energy and Environmental Nanotech Platform, National University of Singapore Suzhou Research Institute, Suzhou, China.

[#]These authors contributed equally: Liyun Liu, Xiaoyi Liu, Ruoqian Gao.

*Corresponding email: xyliu@suda.edu.cn; gaorq@sibet.ac.cn; chengwei.qiu@nus.edu.sg; weili1@ciomp.ac.cn; xfli@suda.edu.cn.

# ABSTRACT

Junction architecture has been the cornerstone for modern photodetection technology and optoelectronic industry[1-16]. However, owing to its intrinsic constraints in the operating bandwidth, dark current, temperature adaptability, and miniaturization, junction-based photodetectors inevitably encounter critical development bottlenecks[17-19]. Here we demonstrate a robust and universal recipe of junction-free semiconductor photodetectors to mitigate aforementioned challenges. An ultrathin-stripe configuration is proposed to overcome the semiconductor bandgap limit by exciting and amplifying the two-photon absorption without high input power. Furthermore, the carrier-dominated photothermoelectric effect can achieve self-driven response signal, effectively weakening the influence of external temperature. The validated junction-free photodetector not only surpasses the state-of-the-art commercial devices in bandwidth (460-1800 nm), dark current (~0.2 pA), temperature adaptability (~ −190 to 150 °C), etc., but presents significant competitiveness in device thickness, cost-effectiveness, and CMOS compatibility. This work is promising to profoundly influence the design strategies and application paradigms of semiconductor photoelectric devices in future.

# INTRODUCTION

The emergence of junction architectures is one of the most significant milestones for photodetection and semiconductor technologies[1-3], directly promoting the birth and development of several giant industries, such as optical communication[4-6], electronic consumption[7-9], new energy[10-12], and industrial automation[13-15]. The core mechanisms in junction-type detectors include the carrier generation via intrinsic absorption and the electron-hole separation driven by junction, which typically give them excellent performance and great competitiveness[16]. However, this maturely developed construction theory also restricts the further performance breakthroughs of such devices. Concretely, the fabrication of junctions requires selecting semiconductor materials with specific bandgap width to excite intrinsic absorption[17,18], as well as stacking layers with different doping concentrations to establish junction region[19], which will inevitably create constraints on the operating bandwidth, dark current, and miniaturization level of the detectors. Meanwhile, harsh environmental temperature will seriously affect the carrier mobility and noise level in the device, consequently making it deteriorated and even inoperable[20,21]. It is extremely difficult to fundamentally break above bottlenecks merely relying on the existing technology frame.

In this work, we propose a completely different but simple photodetector design strategy based on the junction-free architecture, aiming at breaking the device bottlenecks from multiple perspectives. The key of this scheme lies in the ultrathin stripe-type configuration: when the thickness of semiconductor material decreases to dozens of nanometers, its internal two-photon absorption (TPA)[22] and photothermoelectric (PTE)[23] processes can be dramatically enhanced.

First, with the modulation of PTE electric field, the excitation of TPA no longer requires high input energy, which can easily break the semiconductor bandgap constraint; meanwhile, the carrier-dominated PTE effect will greatly stimulate the directional transport of carriers, thereby forming the self-driven response signal and reducing the negative influence of harsh environmental temperature. Accordingly, we design and fabricate an ultrathin Si stripe-type (USiS) photodetector, which not only significantly outperforms the state-of-the-art commercial Si detectors in terms of operating bandwidth, dark current, temperature adaptability, etc., but also possesses great competitiveness in ultrathin thickness and easy processing. This strategy is expected to deeply influence the future pattern of semiconductor optoelectronic technology fields.

# MAIN TEXT

We firstly demonstrate the structure frameworks and physical mechanisms of a typical commercial Si detector and the USiS (Fig. 1a,b). Apparently, our device constructed by junction-free architecture and TPA-PTE mechanisms is entirely different from the mainstream form[3]. Such concise device structure also results in a remarkable simplification of fabrication steps (Supplementary Fig. S1). We hereby demonstrate a small USiS detector array (Fig. 1c) to carefully explain its working principles: both the TPA and the PTE effect in semiconductor Si will significantly enhance when its thickness ($d$) decreases towards “ultrathin” range, namely, dozens of nanometers (Fig. 1d). The TPA intensity can be reflected by its coefficient $\beta$ extracted from Z-scan tests (Supplementary Fig. S2)[24]. Obviously, the value of $\beta$ obtained from ultrathin Si film is 4 orders of magnitude higher than that of bulk Si. Similar results have also been observed in another commonly-used semiconductor—GaN (Supplementary Fig. S3), indicating that this phenomenon is widely present in various semiconductors. It originates from the spontaneous modulation of PTE electric field ($E_{PTE}$)[25-27], whose value is proportional to the temperature difference ($\Delta T$) in the stripe[28]. In the USiS, the designed half-shield configuration allows both planar and convergent light to generate temperature difference in the detector. According to the simulations, the temperature gradient will gradually become carrier-dominated as $d$ decreases, which is much more intense and concentrated horizontally than the lattice-dominated mode in thick one (Supplementary Fig. S4)[29]. It will naturally result in a considerable $E_{PTE}$ along the stripe (Supplementary Fig. S5), consequently modulating the $\beta$ dramatically. In contrast, the $\Delta T$ and $\beta$ will rapidly decrease as $d$ increases, constraining this modulation effect within the “ultrathin” range. In addition to the electric field, the temperature rise will also promote the modulation of $\beta$ to a certain extent[30]. In brief, the transverse PTE potential directionally drives the carriers generated by enhanced TPA process, ultimately forming the self-driven response signals in visible and short-wave infrared (SWIR) bands (Supplementary Fig. S6)[31,32].

To confirm the physical mechanisms in the ultrathin Si stripe, some important photoelectric characterizations are conducted through an established testing platform (Supplementary Fig. S7). First, the light spot is irradiated on one side of the stripe with a constant input power, while a bias voltage opposite to the $E_{PTE}$ is applied to the device and slowly increases. Then the $E_{PTE}$ will be gradually counteracted by the external electric field ($E_{ext}$) until the photocurrent signal disappears (Fig. 1e, from right to left). Conversely, reducing $E_{ext}$ equals to releasing more $E_{PTE}$, while the modulated $\beta$ will further facilitate the formation of temperature gradient and $E_{PTE}$, leading to the accelerated increase in the photocurrent (Fig. 1e, from left to right). Apparently, there exist the modulation and feedback relationship between the electric field and the device response[27]. Second, the light spot with a variable incident power ($P_{inc}$) is irradiated at the zero position of PTE potential on the stripe, namely, the PTE potentials on two sides are completely counteracted[33]. In this case, the photocurrent obtained under bias can exclude the interference of PTE effect and only reflect the role of TPA. The fitted slope of the data displayed in the double-logarithmic power-response coordinate system is approximately 2, directly validating the contribution of TPA (Fig. 1f)[27]. Basically, varying the device thickness will not influence this slope (Supplementary Fig. S8). Third, the surface photocurrent mapping (SPM) on the stripe displays significant differences under forward and reverse bias (Supplementary Fig. S9). Under bias, the signal at the zero position of PTE potential is no longer zero (similar to the situation in Fig. 1f), while the PTE potential will amplify the signal when the illuminated area moves towards the electrodes. This set of experiments clearly demonstrates the contributions of TPA and PTE effect to the formation of response signals respectively.

Moreover, the results of Raman mapping tests and related simulations exclude alternative physical explanations for the enhancement of $\beta$, such as defects or stress in the ultrathin Si film (Extended Data Fig. 1a-c)[34,35]. Meanwhile, the I-V and polarization characteristics of the stripes show their junction-free and polarization insensitive features, while excluding the possibility of other photoelectric conversion mechanisms, such as the bulk- and flexo-photovoltaic effects (Extended Data Fig. 1d-k)[36-39]. The influence of different contact types between electrodes and stripes on device performance is discussed as well, confirming that the Ohmic contact is most suitable for the USiS (Supplementary Fig. S10). Attributed to the nature of enhanced TPA and PTE effect, the proposed USiS detector not only breaks the semiconductor bandgap limit, but also exhibits multiple advantages including unprecedentedly low dark current, good response speed, and self-driven ability. Meanwhile, the USiS also possesses good robustness, especially ultrawide operating temperature range. Considering the concise architecture of the USiS without any junctions, its core competitiveness also involves ultrathin thickness, easy processing, and high CMOS compatibility, satisfying the requirements for industrial-grade production. Compared to the state-of-the-art commercial Si detectors, the USiS has made significant progress from multiple perspectives (Fig. 1g and Supplementary Note 1). The detailed content will be introduced later.

Next, a group of 5×3-μm-wide stripes is integrated in parallel as an individual detector, to maintain each pixel as a square during subsequent array fabrication (Fig. 2a). The essence of designing this detector contains both thickness reduction and width ($w$) control. Through comparative experiments and simulations, the optimal range of $d$ is defined as below 70 nm (Extended Data Fig. 2a-d and Supplementary Fig. S11a); on the other hand, owing to the strong carrier movement guidance effect and slight surface recombination, the USiS comprised of narrow stripes performs better in responsivity and dark current ($I_{\text{dark}}$) (Extended Data Fig. 2e-h and Supplementary Fig. S11b)[40,41]. In addition to above electric characteristics, the images of high spatial resolution spectral scanning also intuitively reveal the effect of size restriction from an optical perspective (Extended Data Fig. 2i-p). When $d$ is sufficiently small, the absorption of stripe in SWIR range is higher than that of neighboring unprocessed Si areas. However, as $d$ increases, this phenomenon disappears. It illustrates that both restrictions for $d$ and $w$ in the USiS are indispensable. Furthermore, the influence of material resistivity on device performance are discussed (Supplementary Figs. S11c and S12). Note that this detector remains available even if the resistivity becomes as high as the intrinsic material, which is also in line with the feature of TPA devices[42,43].

Based on the combination of TPA and PTE effect, the optimized USiS exhibits relatively considerable responsivity from 460 to 1800 nm (Fig. 2b and Extended Data Fig. 3a). If the light power remains identical during the test, the normalized responsivity can be obtained, which decreases rapidly after 1800 nm and accords with the variation trend of TPA coefficient of Si versus wavelength (Supplementary Fig. S13)[44]. In the junction-free architecture, both the carrier thermal diffusion and the defects recombination processes are relatively weak[45], manifesting as extremely low noise spectral density (NSD, Supplementary Fig. S14) and dark current $I_{\text{dark}}$. The latter is even as low as ~0.2 pA, three orders of magnitude lower than that of the commercial Si and InGaAs detectors (Fig. 2c); accordingly, from visible to SWIR regime, most of the switching ratio values (defined as $I_{\text{light}}/I_{\text{dark}}$) of the USiS are larger than 1000, far exceeding the bandgap limit at 1100 nm (Fig. 2d). Furthermore, such low noise will facilitate the amplification and readout of the signals. After connecting the transimpedance amplifier (TIA), the responsivity of this detector at 638 and 1310 nm can be respectively amplified to 30 and 0.4 V/W without distortion (Fig. 2e,f). In contrast, commercial Si and InGaAs detectors exhibit some limitations in SWIR and visible bands, respectively (Supplementary Fig. S15). Additionally, the response speed of the USiS can be investigated by a specialized testing optical path (Supplementary Fig. S16), wherein the response time of the thinner detector is much smaller than that of the thicker one (Fig. 2g,h). We calculate the signal rise/fall time (denoted as $t_r$ and $t_f$) of all prepared USiS, and the results also support this conclusion (Fig. 2i,j). It illustrates that the PTE electric field modulation and carrier ballistic transport effects[46] triggered by thickness restriction are beneficial to improving the detector’s response speed. Applying different bias voltages will introduce a certain degree of impact on the USiS’s performance including responsivity, switching ratio, $I_{dark}$, and response speed, but they overall remain stable (Extended Data Fig. 3b-g and Supplementary Fig. S17). In particularly, the $t_r$ under bias can be as low as ~38 μs, which is much faster than previously reported PTE detectors based on Si or low-dimensional materials[29,47-50], already approaching the theoretical limit of this architecture (Extended Data Fig. 3h and Supplementary Fig. S18).

Due to the inherent efficiency limitation of TPA devices, the required illumination conditions of the USiS are highly concerned. The simple letter images tested under the incident power density of approximately 82 and 41 $mW/cm^2$ are provided, to reflect the weak light detection capability of the USiS beyond bandgap (Extended Data Fig. 4a,b). The results demonstrate that it possesses a certain level of operating ability in SWIR band, even under the typical outdoor illumination conditions. As long as the received light power reaches ~μW level, its signal-to-noise ratio (SNR) will be considerable (Extended Data Fig. 4c). Accordingly, the spontaneous modulation of TPA in the USiS is effective, greatly reducing the operating power density compared to other TPA devices and expanding its application scenarios (Extended Data Fig. 4d)[51-56]. Other important indicators, such as external quantum efficiency (EQE), noise equivalent power (NEP), detectivity ($D*$), dynamic range (DR), and temporal bandwidth are also given, as well as the ideal responsivity, EQE, NEP, and $D*$ calculated by simulations (Supplementary Figs. S19-S21). To highlight its characteristics more clearly, comparisons between the USiS and other representative all-Si detectors, as well as TPA/PTE detectors based on low-dimensional materials, have been made (Supplementary Note 1). It can be seen that the ultrathin stripe configuration overcomes the inherent limitations of Si materials and TPA/PTE effects to a certain extent, which contributes to the comprehensive improvement of device performance.

In practical applications, the robustness is a key factor that must be considered. Firstly, we conduct over 25000 times of the switching cycle test, and the USiS exhibits good stability of continuous work (Fig. 3a,b). Additionally, two unpackaged USiS devices with different resistivity, that are stored for 90 and 150 days respectively, are selected to compare their present and initial responsivity (Fig. 3c,d). The results show that the performance of USiS always remains stable without obvious attenuation. This benefits from that the materials and architectures of the detectors possess good anti-oxidation and anti-corrosion abilities. Subsequently, the temperature adaptability of the USiS has also been studied. The photocurrent and dark current $I_{\text{dark}}$ of the detector are respectively recorded with the environmental temperature shifting from −190 to 170 °C (Fig. 3e). The patterns of scanned letter “T” obtained at −180, 25 and 150 °C are also given (Fig. 3f). Apparently, owing to the joint impact of carrier-dominated PTE and ballistic transport effects, it can operate normally in an ultra-wide temperature range, until the $I_{\text{dark}}$ rapidly increases after 150 °C. The switching ratio and SNR obtained at different temperature further illustrate its outstanding temperature adaptability (Fig. 3g,h)[57]. In addition, the stability of the USiS under the influence of external heat sources is also demonstrated (Extended Data Fig. 5). The above studies reveal that the USiS is expected to operate in both harsh natural conditions and integrated chip environments.

Finally, we represent the potential of the USiS in precise imaging and chip construction. A liquid crystal mask with 20 levels of grayscale has been prepared for the spot-scanning imaging test (Supplementary Fig. S22). The ultimate image obtained at 1310 nm, in which the profile, grayscale (photocurrent intensity) distribution, and hair details of the cat, are extremely close to the mask layout (Fig. 4a-c), indicates greatly high precision in photoelectric signal conversion. Next, a pixelated chip composed of a 16×16 USiS array is designed and prepared (Fig. 4d), wherein the total thickness of the detector is less than 300 nm, far thinner than the sub-millimeter-thick commercial Si photodetectors (Supplementary Fig. S23). The array distribution has been optimized, theoretically ensuring that the internal crosstalk can be effectively suppressed (Supplementary Fig. S24). As a simple demonstration of the array, the images of the Chinese character of “light” are obtained under a mask, respectively at 638 and 1310 nm (Fig. 4e,f). The switching ratio, SNR, and signal repeatability of each pixel are individually studied (Fig. 4g-j). The latter is defined as the photocurrent intensity range in multiple switching times, while its average value corresponds to the position of 100%. A more detailed analysis of the performance distributions for all the pixels in the chip is also provided (Supplementary Fig. S25). Overall, there are no obvious defective pixels in the array, but there exist some performance differences between each pixel owing to the limitations of fabrication and testing conditions in laboratory. This issue is expected to be effectively improved by applying the standardized cleaning, tape-out, and characterization procedures.

## SUMMARY AND OUTLOOK

We demonstrate a robust and universal strategy, namely, constructing ultrathin stripe-type configuration, that enables semiconductor photodetectors to break multiple performance bottlenecks. Owing to the nature of TPA/PTE effects, the proposed USiS exhibits various state-of-the-art performance, including extended operating bandwidth, low dark current, excellent temperature adaptability, etc., far surpassing the level of advanced commercial detectors.

It is worth mentioning that the USiS will be easily combined with micro-lens array, metasurfaces, and even plasmonic structures, to further enhance the energy conversion efficiency and speed. The concise junction-free architecture and simplified fabrication procedures are completely compatible with current CMOS technology, which will benefit the cost reduction, as well as the improvement of device yield and reproducibility in large-scale production. Additionally, the total thickness of hundreds of nanometers enables the USiS to be conveniently applied in the flexible devices.

In addition, the $\beta$ test results of GaN indicate that the application potential of this architecture is far beyond the scope of Si-based devices. Moreover, this strategy is also beneficial for significantly simplifying the usage conditions of TPA devices, which is promising to expand the design idea and application modes for semiconductor and TPA photoelectric devices in future.

# METHODS

## *TPA Coefficient Test*

Firstly, the monocrystalline Si and GaN layers on sapphire substrates were respectively etched by inductively coupled plasma (ICP) etching (STS HRM and ICP 180) to precisely control their thicknesses. Then, a series of Z-scan measurements were completed to observe their third-order nonlinearity, namely, TPA, in the femtosecond (fs) time domain. Using fs-laser (Ic company, PH1 L13215) with wavelengths of 532 and 1310 nm to irradiate Si and GaN samples to excite the TPA phenomena. By recording the changes in the normalized transmission rate in the focal area when the samples were scanned along the direction of the laser beam (z-axis), the TPA coefficient of the samples were thereby calculated using theoretical models. The pulse width and repetition frequency of the laser are 190 fs and 20 Hz, while the input energy at 532 nm and 1310 nm are 1.5 and 56 nj, respectively. Details see Supplementary Note 2.

### *Sample Fabrication*

The samples in this work were prepared from three kinds of the Silicon-On-Insulator (SOI) wafers (Soitec), and the top Si layers are respectively: 1. P-type, boron doped, doping concentration: $\sim 10^{15}$ $cm^{-3}$, resistivity: 8.5-11.5 $\Omega \cdot cm$; 2. P-type, boron doped, doping concentration: $\sim 10^{13}$ $cm^{-3}$, resistivity: greater than 1000 $\Omega \cdot cm$; 3. FZ-type, doping concentration: $\sim 10^{12}$ $cm^{-3}$, resistivity: greater than 2000 $\Omega \cdot cm$. Their crystallographic orientations are $<100>$, and their thicknesses are 220 nm. The wafers were cut into $10 \times 10$ $mm^2$ pieces, and were ultrasonically cleaned by acetone, isopropanol, and deionized water successively. The top Si layers of the samples were then etched by ICP etching (STS MPX HRM System, with $C_4F_6$ rate: 40.2 sccm, $SF_6$ rate: 19.8 sccm, $O_2$ rate: 5 sccm, ICP power: 100 W, RF power: 30 W, vacuum: 5 mTorr), whose thicknesses were measured by the atomic force microscopy (AFM, Dimension Icon). Subsequently, the patterns of the Si stripes were prepared by electron beam lithography (EBL) and ICP plasma etching. The PMMA photoresist is utilized as the mask during etching process, and was removed by soaking in acetone for 30 min. After performing the cleaning process, the locations of metal electrodes were determined via EBL using an alignment mask. The electron beam evaporation coating system (EBS-150) was used to construct the electrodes, consisting of 5-nm-thick Cr (0.2 Å/s) and 100-nm-thick Au (0. 5 Å/s). Finally, the completed samples were obtained through photolithographic lift-off.

The ultimate USiS samples were prepared based on the above steps. Firstly, during the lithography process, five parallel Si stripes should be fabricated rather than the single one. Subsequently, the half-shield layer was added on one side of the stripes to simultaneously achieve the effects of light shielding and heat insulation. A 120-nm-thick $SiO_2$ film, whose area is defined via EBL using an alignment mask, was deposited on one side of the Si stripes by plasma-enhanced chemical vapor deposition method (ICP CVD, with $N_2O$ rate: 80 sccm, $SiH_4$ rate: 17 sccm, ICP power: 200 W, RF power: 150 W, vacuum: 5 mTorr, temperature: 75 ℃). Then, repeat this step and deposit a Cr (5-nm-thick)/Au (120-nm-thick) film on top of the $SiO_2$ film by electron beam evaporation coating system. The area of the Cr/Au film should be slightly smaller than that of the $SiO_2$ film, so as to prevent it from contacting the underlying Si stripe and electrodes and causing a short circuit. When studying the influence of external heat sources, the plasmonic nanostructure arrays composed of Au/$SiO_2$/Au layers were prepared together with the neighboring USiS. In the fabrication of detector chips, only one change should be implemented in the above steps: the horizontal and vertical electrodes were no longer prepared simultaneously, while the latter was deposited with the Au shield film together. Due to the large photosensitive area of the chip, the ultraviolet maskless lithography method (TuoTuo Technology, UV Litho-ACA) was used to define the various patterns instead of the EBL method, that highly improved the preparation efficiency.

### *Raman Mapping Test*

Raman mapping tests were implemented by using a Horiba system equipped with a spectrometer (i-HR550) and a Si CCD detector. An 1800 g/mm grating was adopted to separate the spectra. The linearly-polarized light with a wavelength of 532 nm was focused onto the stripe through a high-magnification objective lens. Raman mapping measurements were performed to characterize the spatial distribution of internal stress and defect density in Si thin films deposited on 200-μm-thick double-side-polished quartz substrates. Spectra were acquired over a Raman shift range of 200-700 $cm^{-1}$ with a laser power of 150 μW and an integration time of 10 s per pixel.

### *Photoelectric Performance Characterization*

A microzone photoelectric test system (Metatest, Mstarter-200) equipped with a microscope, a piezo station, a probe station, and multiple light sources was adopted to evaluate the photoelectric performance of the proposed detectors. The incident light generated from a super-continuum laser (SCL, NKT Photonics, SuperK EXR-15), whose wavelength is selected by an acousto-optic tunable filter (AOTF). Then, the light passed through a couple of coaxial confocal lens (L1, L2), a linear polarizer (LP), a filter, a splitter, and a shutter successively. Finally, it was focused onto the sample surface by using an infrared objective lens, and the photoelectric response properties of the detectors were measured by a semiconductor analyzer. The optical images in measurements were obtained by the same objective lens and were recorded with a CCD camera, to accurately localize the position of the laser spot.

The above basic optical path had to be modified according to different testing items. For instance, when conducting spot-scanning imaging test, the masks (plate with hollow letter, or liquid crystal plate) carried by a precision displacement stage were placed between L1 and L2. The distance between neighboring pixels in the image was determined by the step size of the displacement stage, which was normally set as 0.4-0.5 mm in this work. On the other hand, for evaluating the temperature adaptability of the USiS, a temperature-controlled probe station (INSTEC) was used, which simultaneously allows temperature control, probe electrical testing, optical observation, and sample gas environment control. Each test was conducted only when the temperature stabilized, thereby ensuring the reliability of the experiments. The optical path for waveform test required some additional components such as signal generator, chopper, and lock-in amplifier, to control the rotation frequency of the chopper and generate square wave signals at the corresponding frequency, as well as detect weak signals. In addition to the USiS, we also characterized some performance indicators of a representative commercial Si detector (S8385, HAMAMATSU) for reference.

### *High Spatial Resolution Spectral Scanning*

A built-in push broom scanning system (Dualix, GaiaField-N17E) was adopted to obtain the high spatial resolution images of the Si stripes. The wavelengths range was 900-1800 nm, and was further defined as 1300-1800 nm by a filter in the reflection optical path. A cooled InGaAs detector was used to receive the reflected and transmitted light from the samples.

### *Sample Storage*

All prepared USiS samples were not encapsulated. They were stored in a glove box, where was a clean and dry environment. The $H_2O$ and $O_2$ content inside were both less than 0.01 ppm, and the temperature maintained 25 °C. However, each sample underwent comprehensive characterization before storage, so actually they had been in full contact with the external air (totally more than 3 days).

### *LC Mask Fabrication*

Before fabricating the mask, two solutions were first prepared: a 0.15 wt% SD1 solution, prepared by dissolving azo dye SD1 powder (Dainippon Ink and Chemicals Co., Ltd., Japan) in N,N-dimethylformamide, and a 20 wt% LC solution, prepared by dissolving the LC polymer OCM-A1 (Raitomaterials, China) in propylene glycol monomethyl ether acetate. Then, the prepared SD1 solution was dropped onto a 1-mm-thick glass substrate after chemical cleaning and was spin-coated at 3000 rpm for 30 s. After heating on a hot plate at 100°C for 10 min, the SD1 layer on the glass was exposed to the image plane of the microlithography system constructed by the digital micromirror devices (DMD), to set the orientation angle of the LC molecules in each pixel through the exposure of multiple polarized patterns. The ambient temperature maintained at 25 °C, while the humidity was kept below 40% during exposure. Subsequently, the LC solution was spin-coated on the SD1 surface at 2000 rpm at least in order to ensure its uniformity. Finally, the prepared mask was irradiated by a non-polarized UV lamp for polymerization, while the excess solvent in the LC layer also evaporated during this step[58]. This well-prepared LC mask was able to precisely modulate the polarization direction of linearly polarized light passed through each pixel, thereby forming the greyscale image through spot-scanning process in the orthogonal polarization optical path.

### *Simulations*

A three-dimensional model of the USiS on a $SiO_2$ substrate based on the finite element method was established. By solving the Maxwell’s equations in conjunction with the TPA process, the generation rate of photogenerated carriers and the local heat source distribution were obtained.

The semiconductor continuity and Poisson equations were then solved together with an electron-temperature equation to analyze carrier transport and energy exchange between electrons and the lattice. The resulting temperature distribution within the device was subsequently used to evaluate the PTE current induced by the temperature gradient. Details see Supplementary Note 3.

A numerical model of a device array was established to analyze the electrical crosstalk between adjacent pixels. The simulated model consisted of a $3 \times 3$ pixel array on a $SiO_2$ substrate, where each pixel was comprised of five parallel Si stripes. The coupled Poisson and carrier continuity equations were solved using the Newton iterative method, and the crosstalk effect were evaluated from the resulting electric field, potential, and current in each pixel.

Then, a three-dimensional full-wave electromagnetic finite-element model was established to evaluate the high-frequency crosstalk characteristics of a $16 \times 16$ detector array. By analyzing the electromagnetic coupling and signal transmission between different pixels and row-column channels, the near-end crosstalk, far-end crosstalk, and row-column crosstalk within the array were evaluated.

## REFERENCE

1. Cao, W. et al. The future transistors. *Nature* **620**, 501-515 (2023).
2. Na, N. *et al.* Room temperature operation of germanium–silicon single-photon avalanche diode. *Nature* **627**, 295-300 (2024).
3. Wang, F. *et al.* Next-Generation Photodetectors beyond Van Der Waals Junctions. *Adv. Mater.* **36**, 2301197 (2024).
4. Long, J. et al. A chip-based optoelectronic-oscillator frequency comb. *eLight* **5**, 14 (2025).

5. Wang, W. et al. Free-space terabit/s coherent optical links via platicon frequency microcombs. *eLight* **5**, 8 (2025).

6. Iqbal, M. A. *et al.* Nanostructures/Graphene/Silicon Junction-Based High-Performance Photodetection Systems: Progress, Challenges, and Future Trends. *Adv. Mater. Interfaces* **10**, 2202208 (2023).

7. Ao, M. et al. A RISC-V 32-bit microprocessor based on two-dimensional semiconductors. *Nature* **640**, 654-661 (2025).

8. Park, C. et al. Adaptive electronics for photovoltaic, photoluminescent and photometric methods in power harvesting for wireless wearable sensors. *Nat. Commun.* **16**, 5808 (2025).

9. Xiong, Y. et al. P-type 2D semiconductors for future electronics. *Adv. Mater.* **35**, 2206939 (2023).

10. Wu, H. *et al.* Silicon heterojunction back-contact solar cells by laser patterning. *Nature* **635**, 604-609 (2024).

11. Zheng, J. *et al.* Polycrystalline silicon tunnelling recombination layers for high-efficiency perovskite/tunnel oxide passivating contact tandem solar cells. *Nat. Energy* **8**, 1250-1261 (2023).

12. Wei, R., Xu, T., Ma, M., Elkabbash, M. & Guo, C. Hybrid solar photovoltaic conversion and water desalination via quad-band fano-resonant optical coatings and superwicking cooling. *Light Sci. Appl.* **14**, 165 (2025).

13. Huang, H. et al. In-sensor compressing via programmable optoelectronic sensors based on van der Waals heterostructures for intelligent machine vision. *Nat. Commun.* **16**, 3836 (2025).

14. Zheng, Y. et al. Artificial intelligence-driven approaches in semiconductor research. *Adv. Mater.* **37**, 2504378 (2025).

15. Wu, N. et al. Intelligent nanophotonics: when machine learning sheds light. *eLight* **5**, 5 (2025).

16. Zhou, J., Han, L., Chen, L. & Zhang, Q. Fiber-Shaped Photodetectors: Fundamentals, Advances, and Perspectives. *Adv. Mater.* **37**, 2504006 (2025).

17. Tian, R. *et al.* On-chip graphene photodetectors with a nonvolatile p–i–n homojunction. *Light Sci. Appl.* **14**, 238 (2025).

18. Park, S. et al. Metamorphic InGaAs/InAsPSb quantum well light emitting diodes for operation in the short-wave infrared region. *Adv. Funct. Mater.* **34**, 2406355 (2024).

19. Das, M. *et al.* High-performance p-type field-effect transistors using substitutional doping and thickness control of two-dimensional materials. *Nat. Electron.* **8**, 24-35 (2025).

20. Ma, L., Li, N., Zhou, S., Zhang, X. & Xie, K. Lithium Battery-Powered Extreme Environments Exploring: Principle, Progress, and Perspective. *Adv. Energy Mater.* **14**, 2401157 (2024).

21. Zhang, Y. *et al.* Emerging NH3 MEMS-Sensing Techniques and Application. *Adv. Mater. Technol.* **10**, e00474 (2025).

22. Zhang, Q. et al. Anapole-state-enhanced 2D chiral photodetector operating in the near-infrared second window. *Nat. Commun.* **17**, 2907 (2026).

23. Cai, M. et al. Giant room-temperature terahertz photothermoelectric response mediated by hot carriers at the metal-semimetal interfaces. *Sci. Adv.* **11**, eadv0768 (2025).

24. Wu, Q. et al. Advancements in ultrafast photonics: confluence of nonlinear optics and intelligent strategies. *Light Sci. Appl.* **14**, 97 (2025).

25. Cui, L., Zhu, S. & Sun, M. External electric field manipulating sequential and super-exchange charge transfer in donor-bridge-acceptor system in two-photon absorption. *Physica E* **134**, 114840 (2021).

26. Xia, C. & Spector, H. Nonlinear Franz-Keldysh effect: two-photon absorption in a semiconducting quantum well. *J. Opt. Soc. Am. B* **27**, 1571-1575 (2010).

27. Cui, H. et al. Modulation of the two-photon absorption by electric fields in HgCdTe photodiode. *Appl. Phys. Lett.* **92**, 021128 (2008).

28. Lu, X., Sun, L., Jiang, P. & Bao, X. Progress of photodetectors based on the photothermoelectric effect. *Adv. Mater.* **31**, 1902044 (2019).

29. Dai, W. et al. Giant photothermoelectric effect in silicon nanoribbon photodetectors. *Light Sci. Appl.* **9**, 120 (2020).

30. Sinclair, G., Tyler, N., Sahin, D., Barreto, J. & Thompson, M. Temperature dependence of the Kerr nonlinearity and two-photon absorption in a silicon waveguide at 1.55μm. *Phys. Rev. Appl.* **11**, 044084 (2019).

31. Dai, M. et al. Long-wave infrared photothermoelectric detectors with ultrahigh polarization sensitivity. *Nat. Commun.* **14**, 11 (2023).

32. Dai, M., Zhang, X. & Wang, Q. J. 2D materials for photothermoelectric detectors: mechanisms, materials, and devices. *Adv. Funct. Mater.* **34**, 2312872 (2024).

33. Wang, D. et al. Enhancing the graphene photocurrent using surface plasmons and a p-n junction. *Light Sci. Appl.* **9**, 126 (2020).

34. Becker, M. & Scheel, H. Grain orientation, texture, and internal stress optically evaluated by micro-Raman spectroscopy. *J. Appl. Phys.* **101**, 063531 (2007).

35. Becker, M., Gösele, U., Hofmann, A. & Christiansen, S. Highly p-doped regions in silicon solar cells quantitatively analyzed by small angle beveling and micro-Raman spectroscopy. *J. Appl. Phys.* **106**, 074515 (2009).

36. Wang, Z. et al. Giant infrared bulk photovoltaic effect in tellurene for broad-spectrum neuromodulation. *Light Sci. Appl.* **13**, 277 (2024).

37. Qiao, S. et al. Boosting bulk photovoltaic effect in transition metal dichalcogenide by edge

semimetal contact. *Light Sci. Appl.* **14**, 22 (2025).

38. Jiang, J. et al. Flexo-photovoltaic effect in $MoS_2$. *Nat. Nanotechnol.* **16**, 894-901 (2021).

39. Huang, J. et al. Enhanced photothermoelectric conversion in self-rolled tellurium photodetector with geometry-induced energy localization. *Light Sci. Appl.* **13**, 153 (2024).

40. Wei, J. et al. Geometric filterless photodetectors for mid-infrared spin light. *Nat. Photonics* **17**, 171-178 (2023).

41. Katiyar, A. K. et al. Strain modulation in crumpled Si nanomembranes: Light detection beyond the Si absorption limit. *Sci. Adv.* **10**, eadg7200 (2024).

42. Wu, T., Li, Y., Ge, L. & Feng, L. Field-programmable photonic nonlinearity. *Nat. Photonics* **19**, 725-732 (2025).

43. Gu, L. et al. Giant optical nonlinearity of Fermi polarons in atomically thin semiconductors. *Nat. Photonics* **18**, 816-822 (2024).

44. Lin, Q. et al. Dispersion of silicon nonlinearities in the near infrared region. *Appl. Phys. Lett.* **91**, 021111 (2007).

45. Ülkü, A. et al. Reduction in Dark Current in Photodiodes: A Review. *Micromachines* **17**, 458 (2026).

46. Barrier, J. et al. Long-range ballistic transport of Brown-Zak fermions in graphene superlattices. *Nat. Commun.* **11**, 5756 (2020).

47. Lai, Y. S. et al. Photothermoelectric effects in nanoporous silicon. *Adv. Mater.* **28**, 2644-2648 (2016).

48. Wu, S. et al. Ultra-sensitive polarization-resolved black phosphorus homojunction photodetector defined by ferroelectric domains. *Nat. Commun.* **13**, 3198 (2022).

49. Chen, M. et al. Annealing Temperature-Dependent Terahertz Thermal-Electrical Conversion Characteristics of Three-Dimensional Microporous. *ACS Appl. Mater. Interfaces* **11**, 6411-6420 (2019).

50. Zhu, J. et al. Observation of ultraviolet photothermoelectric bipolar impulse in gallium-based heterostructure nanowires. *Nat. Commun.* **16**, 1186 (2025).

51. Xu, Y. et al. Two-photon absorption flexible photodetector responsive to femtosecond laser. *Opt. Express* **32**, 4334-4345 (2024).

52. Zhang, B. et al. Two-photon absorption induced photocurrent of a $\beta$-$Ga_2O_3$ film photodetector. *Opt. Express* **33**, 6029-6038 (2025).

53. Gao, W. et al. Two-Photon Lasing from Two-Dimensional Homologous Ruddlesden-Popper Perovskite with Giant Nonlinear Absorption and Natural Microcavities. *ACS Nano* **16**, 13082-13091 (2022).

54. Son, B. et al. Efficient Avalanche Photodiodes with a $WSe_2/MoS_2$ Heterostructure via Two-Photon Absorption. *Nano Lett.* **22**, 9516-9522 (2022).

55. Lu, P. et al. Enhancement of Two-Photon Fluorescence and Low Threshold Amplification of Spontaneous Emission of Zn-processed $CuInS_2$ Quantum Dots. *ACS Photonics* **5**, 1310-1317 (2018).

56. Liu, C., Hsiao, H. & Chang, Y. Nonlinear two-photon pumped vortex lasing based on quasi-bound states in the continuum from perovskite metasurface. *Sci. Adv.* **9**, eadf6649 (2023).

57. Jin, P. et al. Realizing nearly-zero dark current and ultrahigh signal-to-noise ratio perovskite X-ray detector and image array by dark-current-shunting strategy. *Nat. Commun.* **14**, 626 (2023).

58. Zhang, D. et al. Multi-channel holography via phase-switchable cascaded liquid crystals for optical secret sharing. *Adv. Funct. Mater.* **35**, 2507754 (2025).

## ACKNOWLEDGEMENTS

We acknowledged Dr. Dapeng Zhang of Institute of Optics and Electronics, Chinese Academy of Sciences for his assistance in LC mask fabrication. This project was supported by the National Natural Science Foundation of China (62120106001 & 62205227 & 62411540033), the Natural Science Foundation of the Jiangsu Higher Education Institutions of China (23KJA510008), the Suzhou Science and Technology Plan Projects (SYG202304), the Key Lab of Advanced Optical Manufacturing Technologies of Jiangsu Province, Soochow University (No. ZZ2311), and the Key Laboratory of Advanced Manufacturing for Optical Systems (KLMSZZ202401). C.-W.Q. acknowledged the financial support by A*STAR MTC White-space Fund (NSTIC Programme: M25W2NS003), and the Competitive Research Program Award (NRF-CRP26-2021-0004 & NRF-CRP30-2023-0003) from the National Research Foundation, Prime Minister's Office, and Ministry of Education (A-8003643-00-00) of Singapore. C.-W.Q. also acknowledged the support from Nanotech Energy and Environment Platform, National University of Singapore (Suzhou) Research Institute (BZ2022056). W.L. acknowledged the support by the National Natural Science Foundation of China (grant nos.

## AUTHOR CONTRIBUTIONS

L.Y.L. and X.Y.L. designed the prototype structures. L.Y.L. fabricated and simulated the detector with assistance from X.Y.L., K.W., X.C.L., Y.Q.Z., C.Z., S.J.W. and J.Y. L.Y.L. and K.W. helped build the test system, L.Y.L. performed the data test and analyzed the data with the help of X.Y.L., R.Q.G., Z.M.W., Y.C.W. and Y.W.S. X.Y.L., R.Q.G., T.B., C.-W.Q., W.L. and X.F.L. organized the project and analyzed the results. L.Y.L. and X.Y.L. wrote the manuscript with comments from X.S.L., X.Y.Z., W.F.D., T.B., C.-W.Q., W.L. and X.F.L. X.Y.L. and X.F.L. supervised the project.

## COMPETING INTERESTS

The authors declare that they have no competing interests.

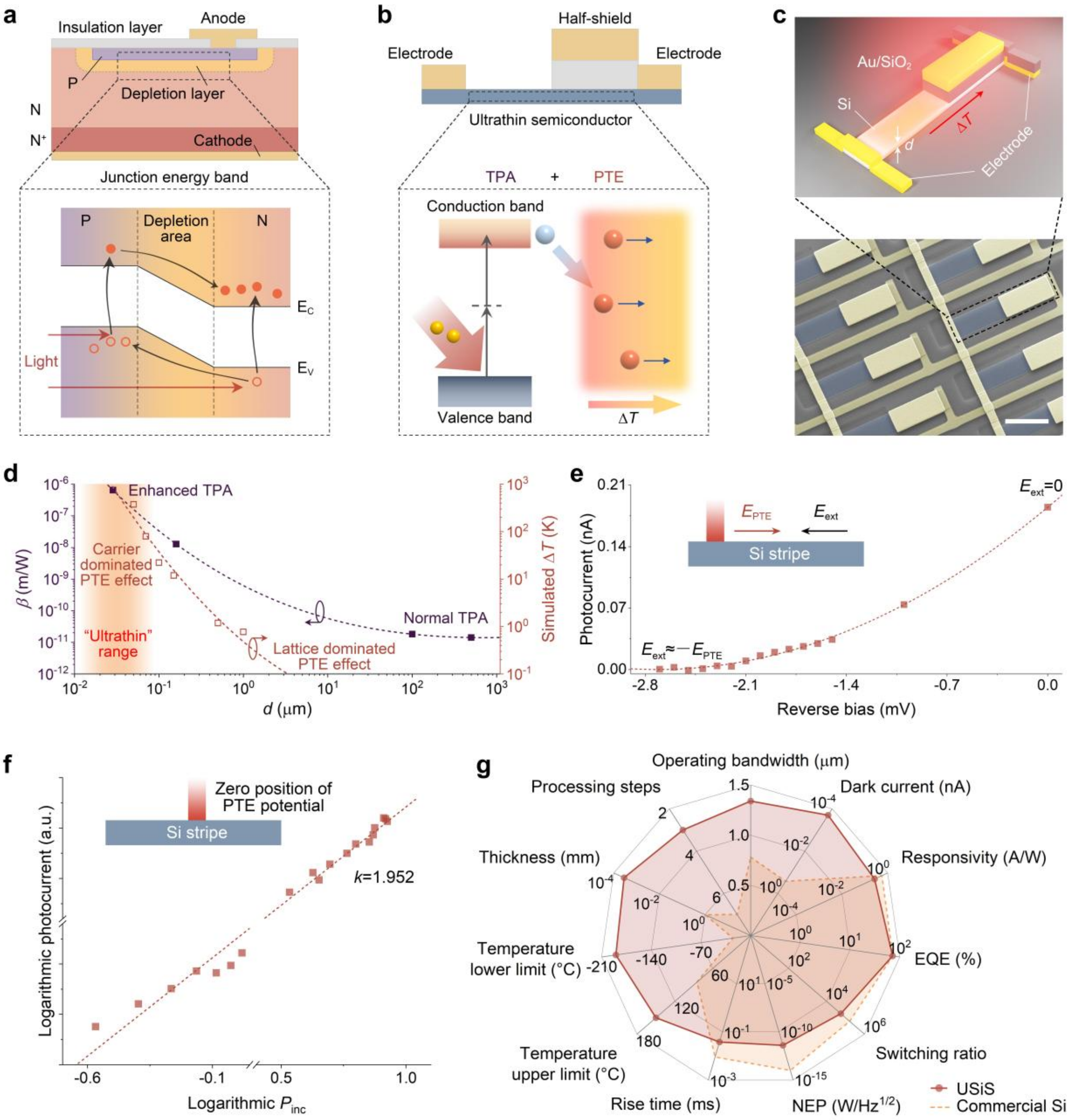

**Fig. 1 Principles and multiple advantages of the USiS. a**, Schematic of the framework structure and physical mechanisms of the representative intrinsic junction-type detector. **b**, Schematic of the framework structure and physical mechanisms of the USiS. **c**, Schematic of the USiS with half-shield configuration, and the scanning electron microscope (SEM) image of the small USiS array. The scalebar represents 5 μm. **d**, Influences of semiconductor Si thickness on TPA coefficient $\beta$ and simulated temperature difference $\Delta T$. **e**, Dependence of photocurrent in the USiS on the reverse bias. The dashed lines in **d,e** are the polynomial fitting curves. **f**, Dependence of photocurrent of the USiS with $d=28$ nm on $P_{inc}$ in double-logarithmic coordinate. The dashed line is the linear fitting curve with a slope of 1.952. **g**, Comprehensive comparison between commercial Si and USiS detectors.

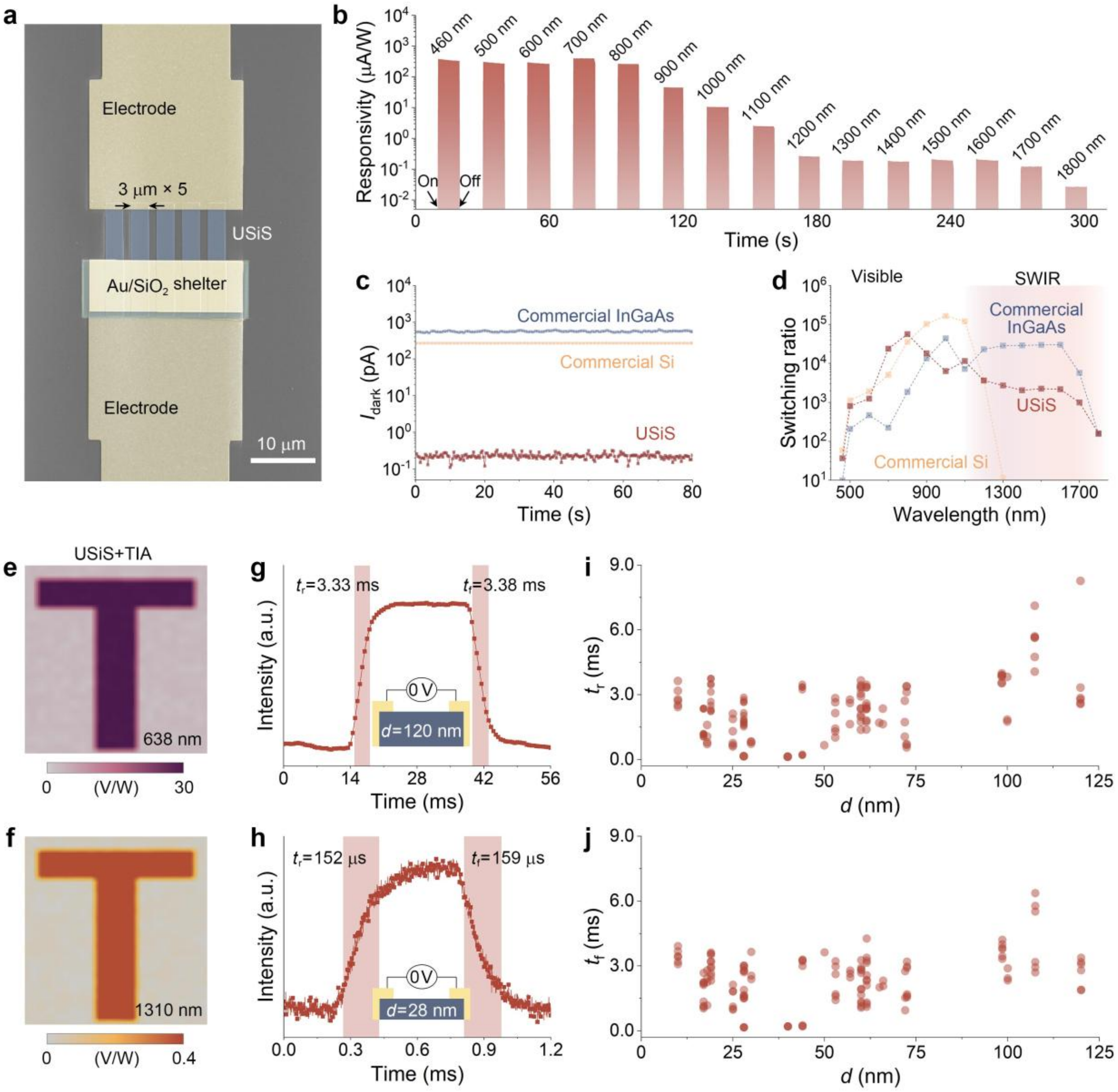

**Fig. 2 Photoelectric performance of the USiS.** **a**, SEM image of the USiS with 5 parallel stripes. **b**, Responsivity of the USiS from 460 to 1800 nm. The shutter in optical path switches every 10 s during the test. **c,d** $I_{dark}$ and switching ratio (460-1800 nm) of the commercial Si and InGaAs detectors, as well as the USiS. **e,f** Images of scanned letter “T” of response intensity for the USiS connected with TIA, respectively at 638 and 1310 nm. **g,h** Typical waveforms of the USiS with $d$=120 and 28 nm, respectively. The insets are the schematics of thickness and bias conditions of the devices. **i,j** Relationships of $t_r$ and $t_f$ versus $d$ in the prepared USiS samples. The wavelength adopted in **g-j** is 1310 nm.

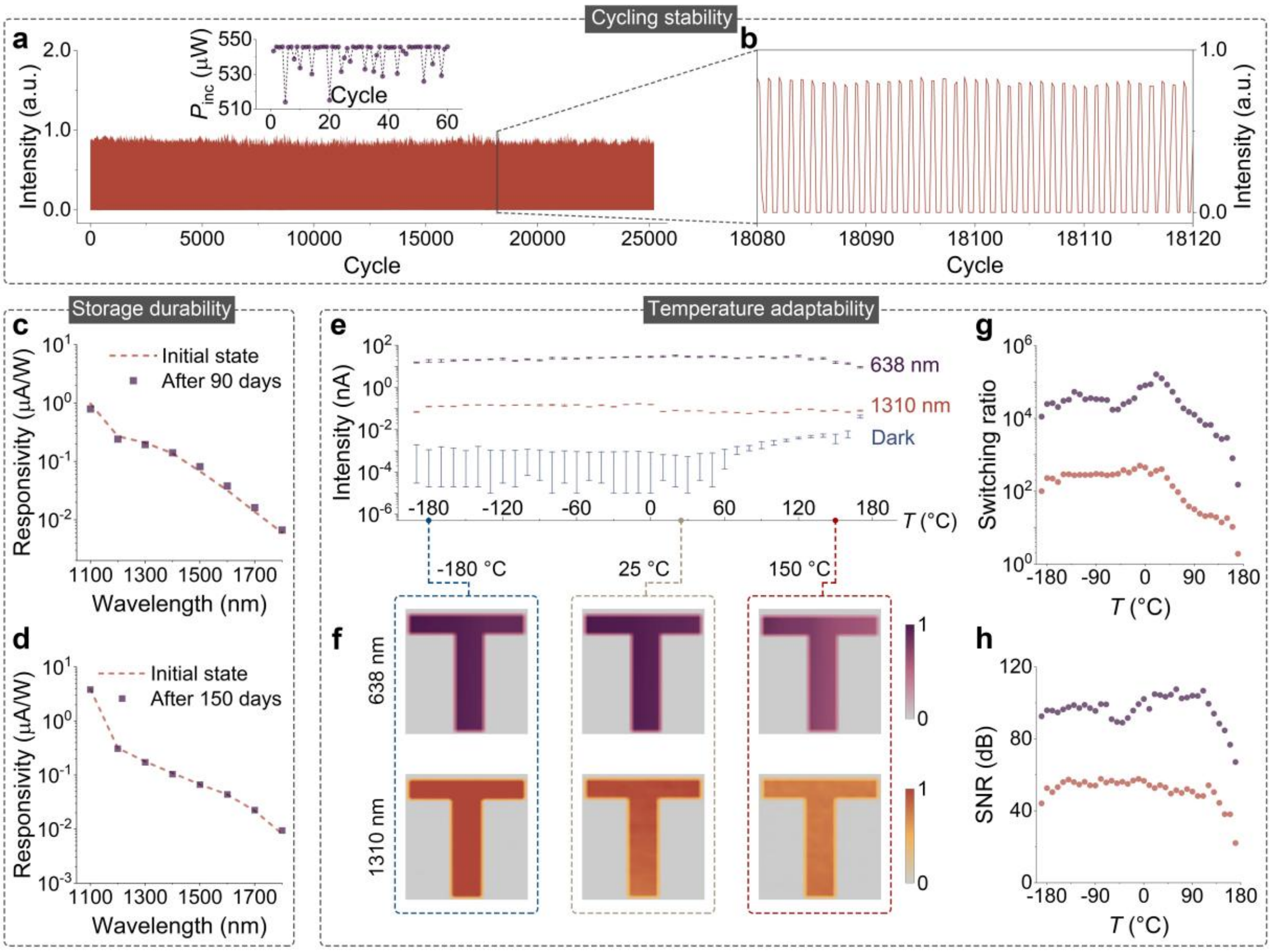

**Fig. 3 Robustness of the USiS.** **a**, Switching cycle test result of the USiS during over 25000 cycles. The inset is the input light power during 60 cycles. **b**, Part of the switching cycle test result. **c,d**, Initial and present responsivity of two USiS samples without encapsulations. Their storage times are 90 and 150 days, respectively. **e**, Response intensity ranges of the USiS at the wavelengths of 638 and 1310 nm, as well as that of the $I_{dark}$, when the environmental temperature shifts from −190 to 170 °C. **f**, Visible (638 nm) and SWIR (1310 nm) images of scanned letter “T” of normalized response intensity for the USiS, respectively at the temperature of −180, 25 and 150 °C. **g,h** Relationships of switching ratio and SNR of the USiS at the wavelengths of 638 and 1310 nm versus environmental temperature. The $P_{inc}$ of 638 and 1310 nm adopted in **e-h** are approximately 0.17 and 2.35 mW, respectively.

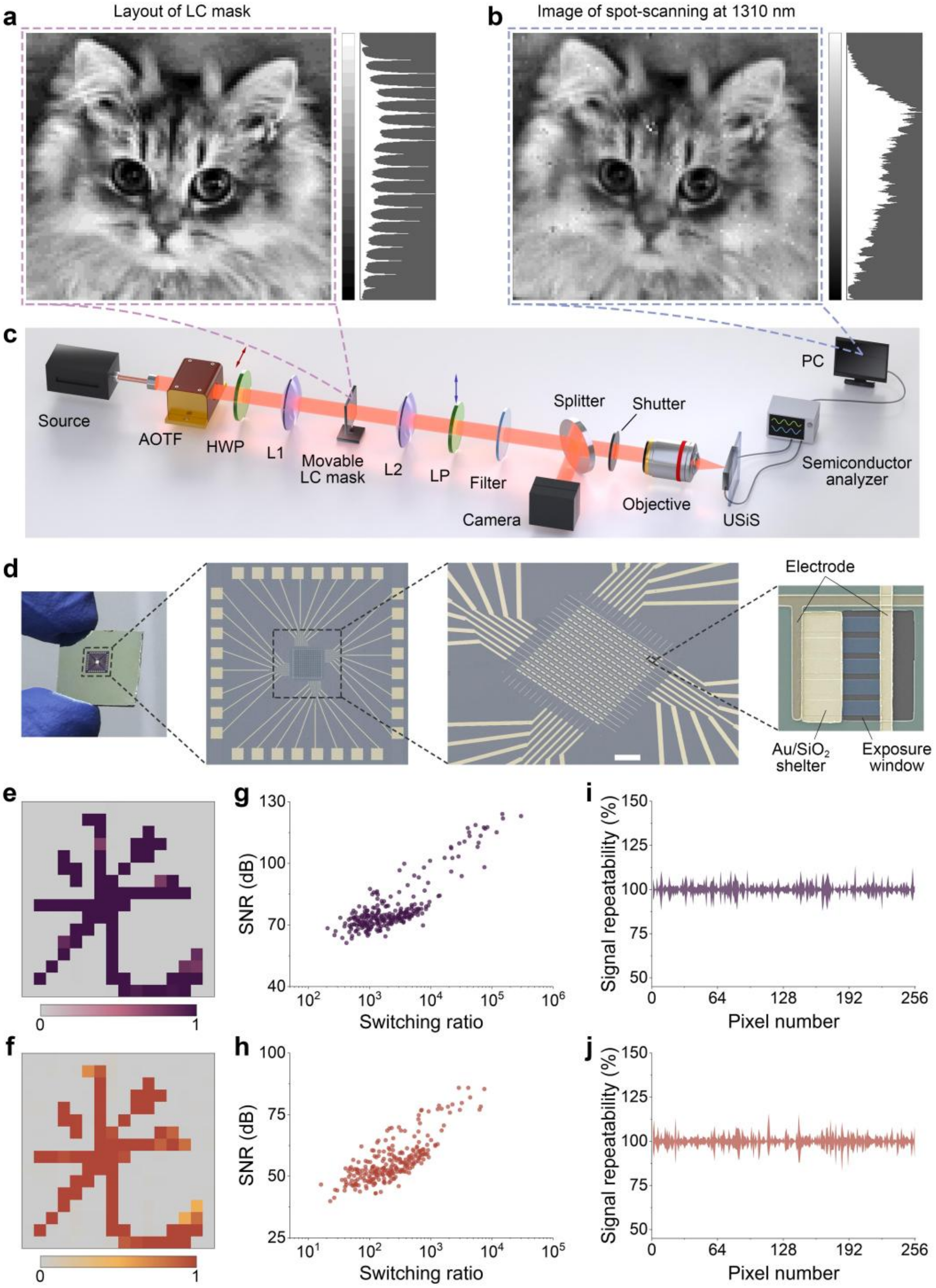

**Fig. 4 Precise imaging and chip construction capabilities of the USiS.** **a,b** Layout of LC mask, and its spot-scanning image of the response intensity of the USiS at the wavelength of 1310 nm. The right insets are respectively input and output greyscale levels. **c**, Optical path of the spot-scanning test. **d**, Photo and SEM images of the prepared 16×16 pixelated chip under different magnifications. The scalebar represents 100 μm. **e,f** Normalized images generated by the chip under a mask of the Chinese character of “light”. **g,h** Switching ratio and SNR of each pixel in the chip. **i,j** Signal repeatability of each pixel in the chip. The wavelength adopted in **e,g** and **i** is 638 nm, while the wavelength adopted in **f,h** and **j** is 1310 nm.

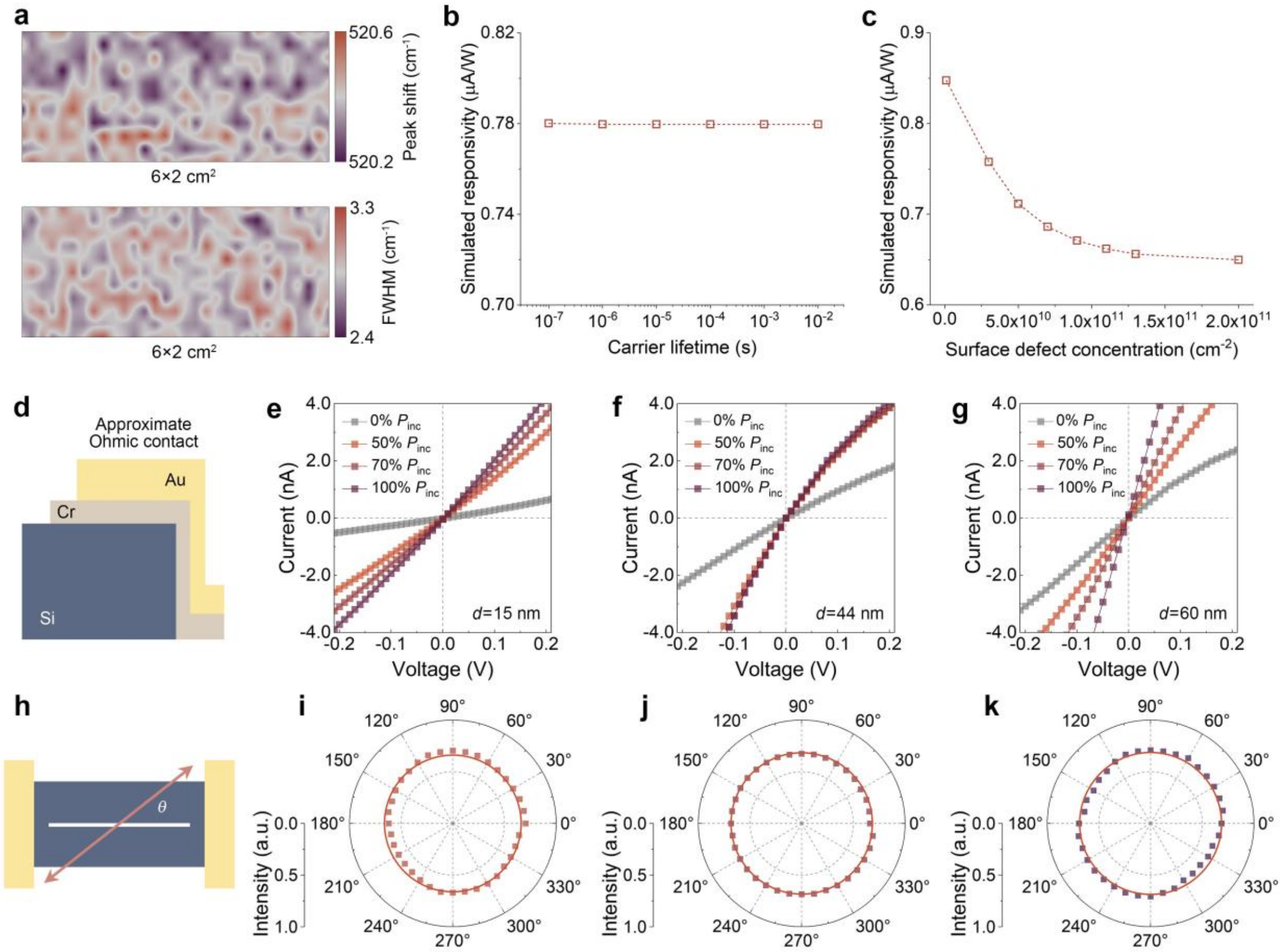

**Extended Data Fig. 1 Exclusion of alternative physical explanations in the USiS. a**, Peak shift and full width at half maximum (FWHM) results of Raman mapping tests on the ultrathin Si film. **b**, Dependence of simulated responsivity on the carrier lifetime determined by bulk defect concentration. The Shockley-Read-Hall model was adopted to reflect the bulk defect concentration by the carrier lifetime. **c**, Dependence of simulated responsivity on the surface defect concentration. **d**, Schematic of the contact structure between electrode and stripe. **e-g** I-V characteristics of the USiS with different $d$. The data are measured under different $P_{inc}$. **h**, Schematic of the polarization angle of the linearly-polarized incident light. **i-k** Response polarization sensitivity of the USiS with different $d$. The wavelength adopted in **e-g** and **i-k** is 1310 nm.

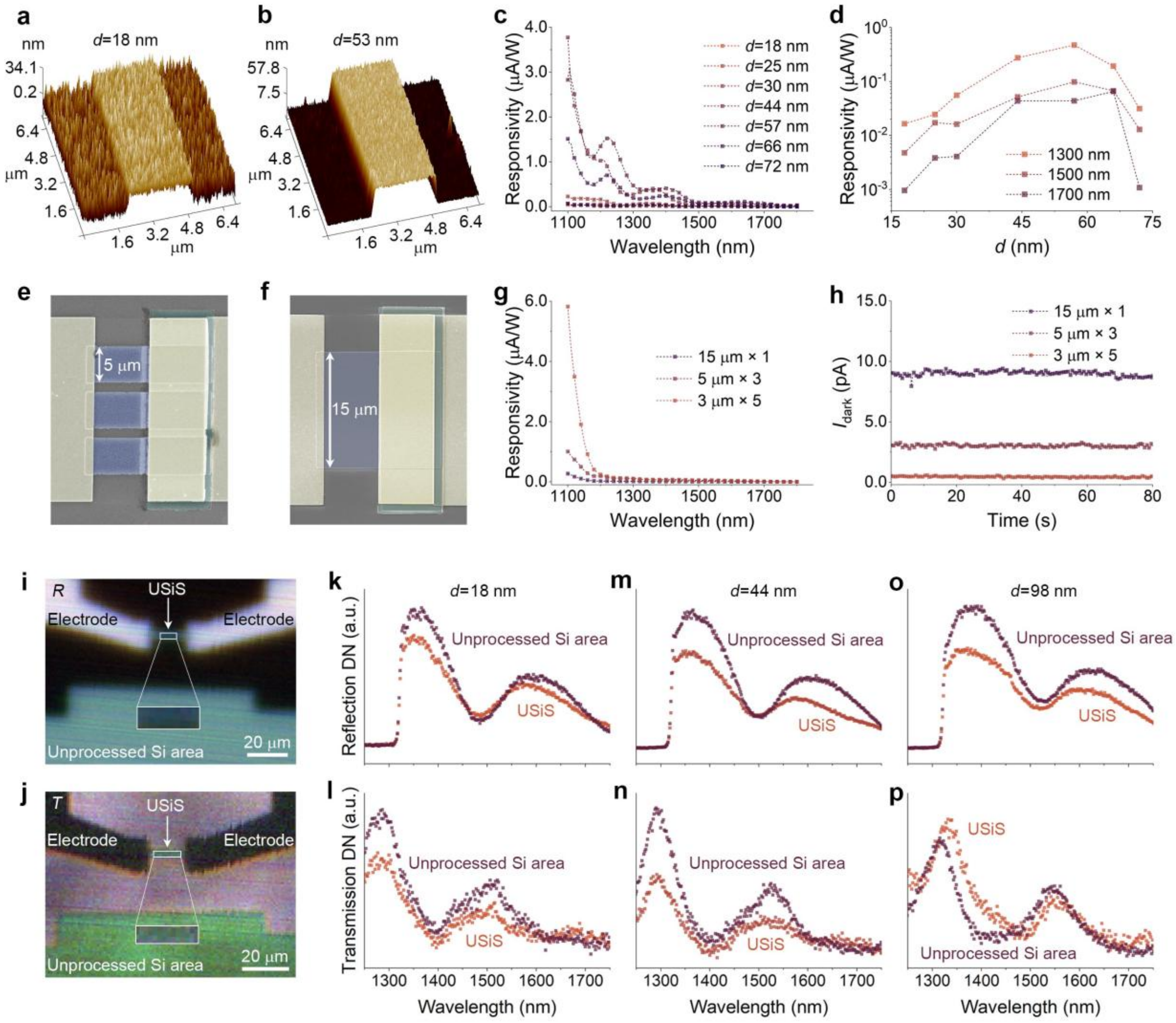

**Extended Data Fig. 2 Influences of the thickness and width restrictions on the USiS. a,b** AFM images of the USiS with $d$=18 and 53 nm, respectively. **c**, Responsivity of the USiS with different $d$ in SWIR range. **d**, Relationships of responsivity of the USiS at respectively 1300, 1500 and 1700 nm versus $d$. **e,f** SEM images of the USiS devices with 5 μm×3 and 15 μm×1 stripes. **g,h** Responsivity in SWIR range and $I_{dark}$ of the USiS devices with 15 μm×1, 5 μm×3, and 3 μm×5 stripes. **i,j** Reflection and transmittance images of high spatial resolution scanning of the USiS. **k-p** Reflection and transmittance digital number (DN) of the USiS and neighboring unprocessed areas with different d in SWIR range.

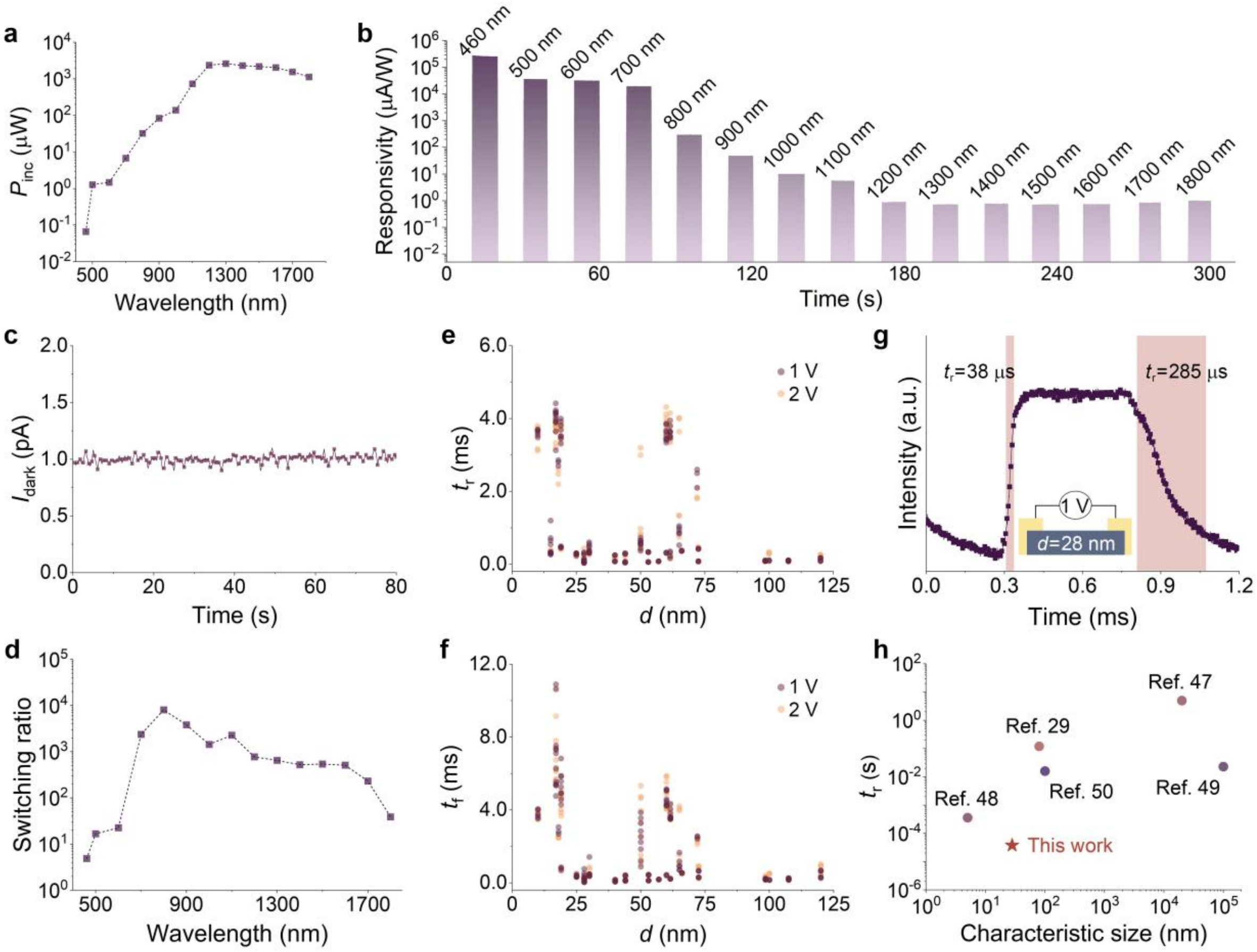

**Extended Data Fig. 3 Photoelectric performance of the USiS under bias.** **a**, Incident light power adopted in the experiments from visible to SWIR regime. **b**, Responsivity of the USiS from 460 to 1800 nm under 1 V bias. **c,d** $I_{dark}$ and switching ratio (460-1800 nm) of the USiS under 1 V bias. **e,f** Relationships of $t_r$ and $t_f$ versus $d$ in the USiS under bias. **g**, Typical waveform of the USiS with $d$=28 nm under 1 V bias. The inset is the schematic of thickness and bias conditions of the device. The wavelength adopted in **e-g** is 1310 nm. **h**, Dependence of $t_r$ for the USiS versus characteristic size. The results of typical literature regarding various PTE devices are also given for reference.

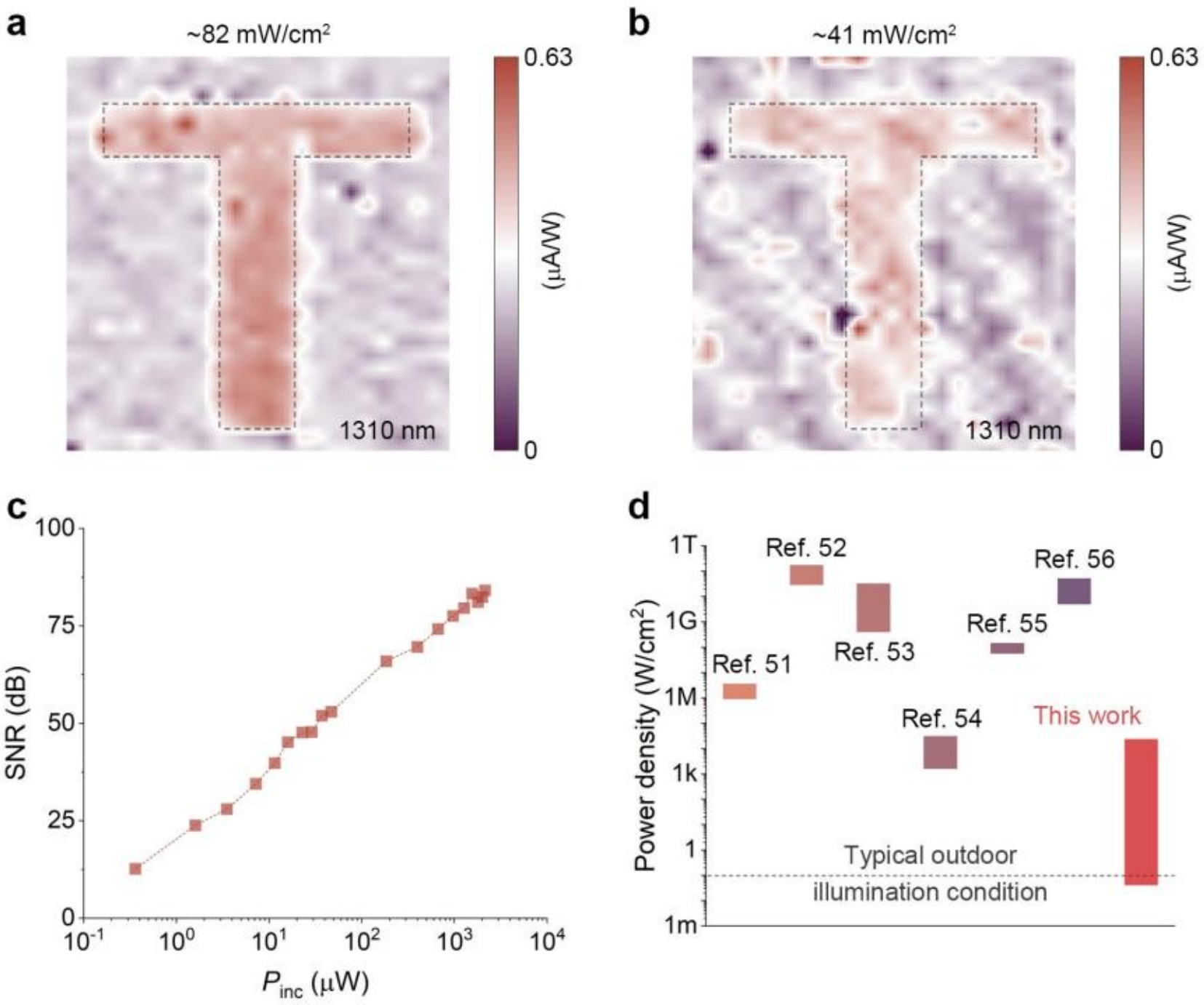

**Extended Data Fig. 4 Operating illumination conditions for the USiS. a,b** Images of scanned letter “T” for the USiS, respectively obtained under the incident light power density of approximately 82 and 41 $mW/cm^2$. **c**, Dependence of the USiS’s SNR on $P_{inc}$ at 1310 nm. **d**, Comparison of operating power density between the USiS and other representative TPA devices.

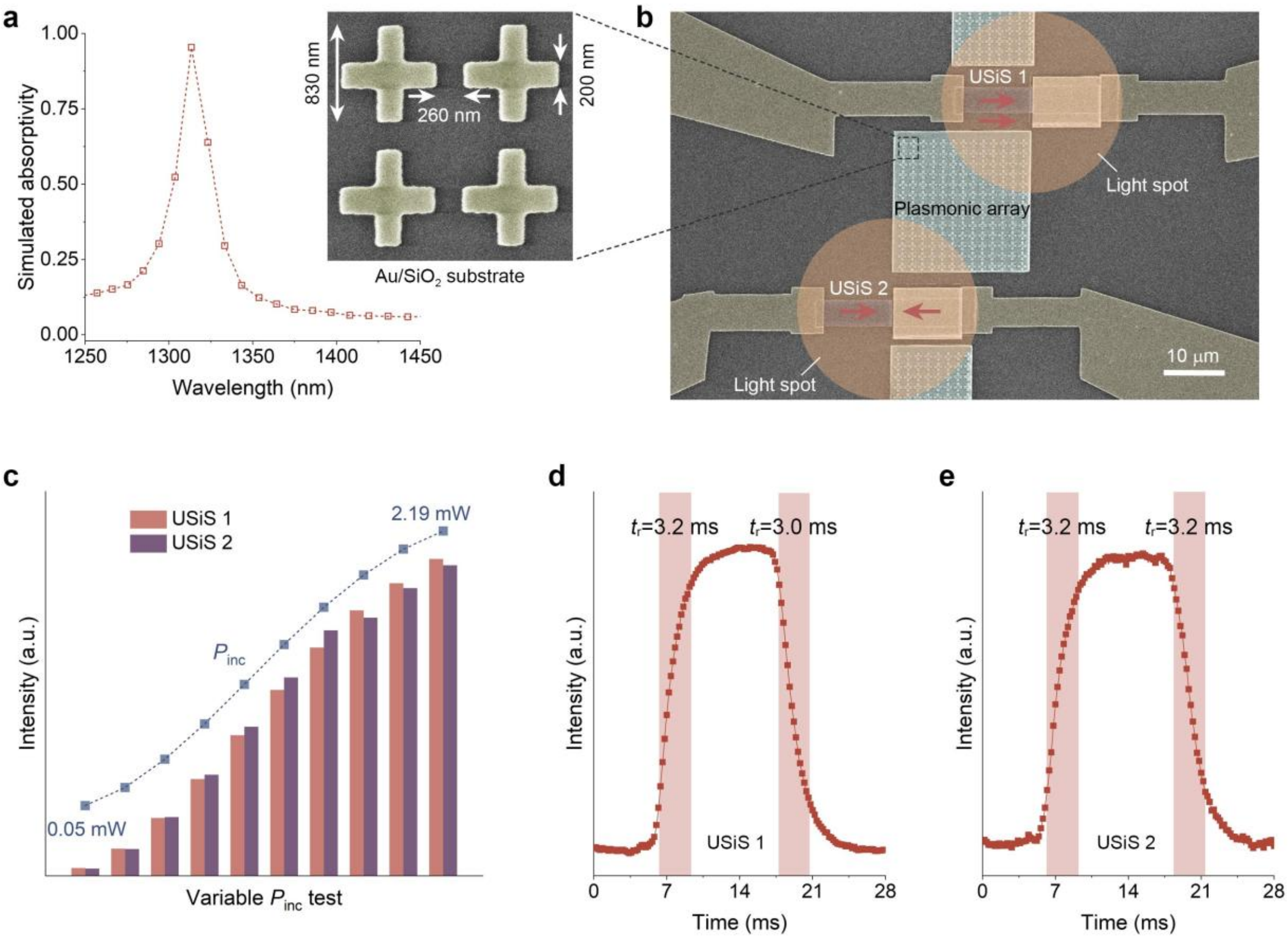

**Extended Data Fig. 5 Analysis of the influence of external heat sources on the USiS performance. a**, Simulated absorptivity and structural parameters of the designed plasmonic nanostructure array. **b**, SEM image of the plasmonic array and two neighboring USiS detectors. Under illumination, the directions of temperature gradient generated in two USiS detectors are respectively same as and opposite to the direction of the heat flux generated by the plasmonic array. **c**, Response intensity of two USiS as $P_{inc}$ increases. **d,e** Response waveforms of two USiS. The wavelength adopted in **c-e** is 1310 nm.